\documentclass[aps,prl,reprint,superscriptaddress,longbibliography,floatfix,preprintnumbers]{revtex4-2}
\pdfoutput=1
\usepackage{amsmath,amssymb,graphicx}
\usepackage[colorlinks=true,linkcolor=blue,citecolor=blue,urlcolor=blue]{hyperref}

\begin{document}

\preprint{Working paper}
\title{Power law of SU(2) symmetry restoration set by the initial state}

\author{Mira\c{c} Kerem Maden}
\email[Contact author: ]{mmaden25@ku.edu.tr}
\affiliation{Department of Physics, Ko\c{c} University, 34450 Sar{\i}yer, Istanbul, T\"urkiye}
\author{Fatih Ozaydin}
\affiliation{Institute for International Strategy and Emerging Technologies, Tokyo International University, Tokyo 170-0013, Japan}
\affiliation{Data Science \& AI Major, Tokyo International University, Tokyo 170-0013, Japan}
\affiliation{Nanoelectronics Research Center, Istanbul, T\"urkiye}
\author{\"Ozg\"ur E. M\"ustecapl{\i}o\u{g}lu}
\affiliation{Department of Physics, Ko\c{c} University, 34450 Sar{\i}yer, Istanbul, T\"urkiye}
\affiliation{T\"UB\.{I}TAK Research Institute for Fundamental Sciences (TBAE), 41470 Gebze, T\"urkiye}

\date{December 30, 2026}

\begin{abstract}
Random circuits that conserve total spin restore a broken SU(2) symmetry locally as a power of time. We show that the initial state sets the exponent. Qubits start in clusters in the same entangled state; $l$ is the smallest number of qubits of a cluster whose joint state changes under rotations. Averaged over circuits, qubits perform random walks; a block is asymmetric only if at least $l$ of its qubits started in one cluster. After $t$ layers the asymmetry decays as $t^{-(l-1)d}$ in $d$ dimensions, which gives a quantum Mpemba effect. Data on 48 superconducting qubits agree with exact circuit averages.
\end{abstract}

\maketitle

In a tilted ferromagnetic state of a chain of spin-$\frac12$ particles, every spin points along the same direction at an angle $\theta$ from the $z$ axis. For $0<\theta\le\frac{\pi}{2}$, a rotation of all spins about the $z$ axis changes the tilted ferromagnetic state, so the state breaks the U(1) symmetry generated by the $z$ component of the total spin. Under the XX Hamiltonian, which conserves the $z$ component of the total spin, the state of the whole chain remains asymmetric at all times. The reduced density matrix of a short segment of the chain, however, becomes invariant under rotations about the $z$ axis at late times~\cite{Ares2023}. The entanglement asymmetry of the segment~\cite{Ares2023} is the increase of the von Neumann entropy when the reduced density matrix is averaged over all rotations about the $z$ axis. The increase is zero exactly when the reduced density matrix is invariant under the rotations, and positive otherwise~\cite{GourMarvianSpekkens2009}. Of two chains with different tilt angles, the chain that is tilted further starts with the larger entanglement asymmetry but has the smaller entanglement asymmetry at late times~\cite{Ares2023,Ares2025,YuLiuZhang2025}. The reversal of the order is called the quantum Mpemba effect, after the observation that hot water can freeze faster than cold water~\cite{MpembaOsborne1969,Teza2026}.

We study dynamics with the larger symmetry group SU(2): the dynamics conserves all three components of the total spin and is unchanged when the same rotation, about any axis, is applied to every spin. In non-integrable systems with SU(2) symmetry, spin spreads by diffusion~\cite{Glorioso2021,MoudgalyaMotrunich2024}, and correlations of the spin, which carry the asymmetry, decay as a power of time~\cite{Delacretaz2026,Lastres2026}. We ask whether the initial state can change the exponent of the power law.

\begin{figure*}[t]
\includegraphics[width=\linewidth]{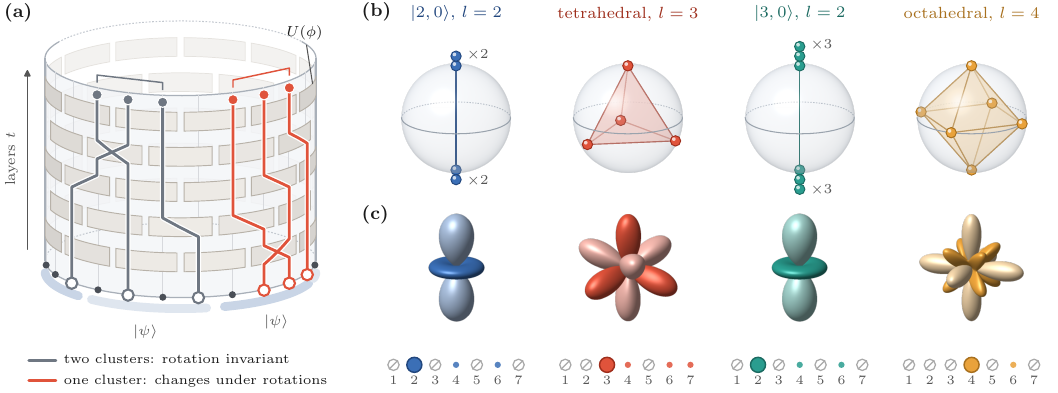}
\caption{The initial state decides which groups of qubits change under rotations. (a) Circuit on the chain, drawn as a cylinder; the number of layers $t$ increases upward. Arcs: clusters of four sites in the state $|\psi\rangle$. Tiles: gates $U(\phi)$. Lines: three qubits of the tetrahedral chain, followed from three sites at the top back to the sites of the three qubits at $t=0$. Grey lines: the sites at $t=0$ lie in two clusters, and the joint state of the three qubits is rotation invariant. Red lines: the sites at $t=0$ lie in one cluster, and the joint state changes under rotations. (b) Majorana stars of the four states: the $2S$ points on the unit sphere that fix a state of a spin $S$ up to a phase~\cite{Majorana1932}; $\times2$ and $\times3$ mark two and three stars at one point. (c) Anisotropy $K_l(\hat u)$ of Eq.~(\ref{eq:K}), computed exactly from the four states: the distance of the surface from the center along $\hat u$ is proportional to $|K_l(\hat u)|$, dark where $K_l(\hat u)>0$ and light where $K_l(\hat u)<0$. Circles numbered 1 to 7: the modes of asymmetry of spin $r=1$ to 7. Crossed circle: a mode that is zero by the symmetry of $|\psi\rangle$. Large circle: the slowest mode, $r=l$. Small dot: a mode that decays faster.}
\label{fig:system}
\end{figure*}

We consider qubits (spins $\frac12$) on a chain with periodic boundary conditions or on a square lattice. Each gate acts on two neighboring qubits, conserves the total spin, and has a random angle [Fig.~\ref{fig:system}(a)]. The gates are applied in layers, and $t$ denotes the number of layers. At $t=0$ the qubits form clusters of four or six neighboring qubits, and every cluster is in the same entangled state. We call a state of several qubits rotation invariant if the state does not change when the same rotation is applied to each of the qubits. We denote by $l$ the smallest number of qubits of one cluster whose reduced density matrix is not rotation invariant. The four cluster states that we study have $l=2$, 3 or 4 [Fig.~\ref{fig:system}(b)]. We quantify the asymmetry of the qubits in a block of neighboring sites by the entanglement asymmetry, now with the average taken over all rotations about all axes. For the state averaged over the random angles of the gates, we find that the entanglement asymmetry decays at late times as $t^{-(l-1)d}$, where $d$ is the dimension of the lattice. The initial state therefore determines the exponent through $l$.

The exponent follows from a random walk of the qubits. Averaged over the random angle, a gate exchanges its two qubits with probability $\frac12$ and leaves the two qubits in place with probability $\frac12$~\cite{Claeys2022}. In the state averaged over the angles of all gates, every qubit therefore performs a random walk on the lattice [Fig.~\ref{fig:system}(a)]. Qubits that started in different clusters are uncorrelated, and fewer than $l$ qubits of one cluster are in a rotation-invariant state. The reduced density matrix of the qubits on a set of sites therefore changes under rotations only if $l$ of the qubits started in the same cluster. The first of the $l$ qubits may have started in any cluster, because all clusters are in the same state. After $t$ layers, a random walk has spread over a region of order $t^{d/2}$ sites, so each of the other $l-1$ qubits started in the cluster of the first qubit with a probability proportional to $t^{-d/2}$. The probability that all $l$ qubits started in one cluster is therefore proportional to $t^{-(l-1)d/2}$. At late times, the entanglement asymmetry is proportional to the square of the probability~\cite{SM}. The entanglement asymmetry therefore decays as $t^{-(l-1)d}$.

Of two initial states, the state with the larger $l$ therefore has the smaller entanglement asymmetry at late times, even if the state with the larger $l$ starts with the larger entanglement asymmetry. The reversal of the order is a quantum Mpemba effect. On 48 qubits of a superconducting processor, the measured correlations among $l$ qubits on the sites of one initial cluster, for $l=2$, 3 and 4, agree with the exact values for the state averaged over the gate angles within 5\% to 10\%, for up to 23 layers. The 23 layers do not reach the late-time power law. To our knowledge, no earlier work relates the exponent of the restoration of SU(2) symmetry under spin diffusion to the initial state; the effect of the initial state on SU(2) symmetry restoration has been studied in random circuits~\cite{Liu2024} and conformal field theory~\cite{Fujimura2026}.

\textit{Setup}---The chain is a ring of $L$ sites, numbered $0,1,\dots,L-1$, and each site carries one qubit. A gate acts on the two qubits of two neighboring sites:
\begin{equation}
U(\phi)=e^{-i\phi\,\mathrm{SWAP}/2}=\cos\frac{\phi}{2}\,I-i\sin\frac{\phi}{2}\,\mathrm{SWAP}.
\label{eq:gate}
\end{equation}
The operator SWAP exchanges the states of the two qubits, and $I$ is the identity operator. The angle $\phi$ is drawn independently for every gate, uniformly from $[0,2\pi)$. Every gate conserves the three components of the total spin and commutes with every global rotation, the same rotation applied to every qubit~\cite{MarvianLiuHulse2024}. Up to a global phase, every gate on two qubits that commutes with every global rotation is a gate $U(\phi)$~\cite{MarvianLiuHulse2024}. Odd layers act on the pairs of sites $(1,2),(3,4),\dots$, and even layers act on the pairs $(0,1),(2,3),\dots$ [Fig.~\ref{fig:system}(a)]; layer 1 is odd.

At $t=0$ the chain is divided into consecutive clusters of $N$ neighboring sites, starting with the sites 0 to $N-1$. The qubits of every cluster are in the same pure state $|\psi\rangle$, with the same orientation in every cluster. The state $|\psi\rangle$ is invariant under every permutation of the $N$ qubits, so the $N$ qubits form one spin $S=N/2$. We write $\vec S$ for the spin operator of a cluster, the sum of the spins of the $N$ qubits, and $|S,m\rangle$ for the state of the cluster with the component $m$ of the spin along the $z$ axis. We study four states [Fig.~\ref{fig:system}(b)]: $|2,0\rangle$ with $l=2$ and the tetrahedral state with $l=3$ for $N=4$, and $|3,0\rangle$ with $l=2$ and the octahedral state with $l=4$ for $N=6$. Table~S1 of the Supplemental Material (SM)~\cite{SM} gives the tetrahedral state and the octahedral state in the basis $|S,m\rangle$. All four states have zero mean spin, $\langle\psi|\vec S|\psi\rangle=0$; a nonzero mean spin is conserved and keeps every block asymmetric~\cite{AresLack2023}. We name a chain after the state of the clusters, for example the tetrahedral chain. On the square lattice, the clusters are squares of $2\times2$ sites~\cite{SM}.

A block $A$ is a fixed set of $|A|$ sites, and $\rho_A$ is the reduced density matrix of the qubits on the sites of $A$. We denote by $\mathcal G\rho_A$ the average of $\rho_A$ over all global rotations, with the uniform (Haar) measure on SU(2). The difference $\rho_A-\mathcal G\rho_A$ is the asymmetric part of $\rho_A$. The entanglement asymmetry~\cite{Ares2023,Russotto2025} is the von Neumann entropy of $\mathcal G\rho_A$ minus the von Neumann entropy of $\rho_A$:
\begin{equation*}
\Delta S_A=\mathrm{tr}[\rho_A\ln\rho_A]-\mathrm{tr}[\mathcal G\rho_A\ln\mathcal G\rho_A].
\end{equation*}
We also use the R\'enyi-2 asymmetry $\Delta S_A^{(2)}=\ln[\mathrm{tr}\rho_A^2/\mathrm{tr}(\mathcal G\rho_A)^2]$, because experiments measure $\Delta S_A^{(2)}$~\cite{Joshi2024}. The asymmetric part of $\rho_A$ is a sum of parts labeled by a spin $r=1,2,\dots$. A global rotation changes the part of spin $r$ in the same way as the state of a spin $r$. The part of spin $r$ is called the mode of asymmetry of spin $r$~\cite{MarvianSpekkens2014PRA}, and the weight of a mode is the trace of the square of the mode.

A single circuit is one circuit with all gate angles fixed. The circuit-averaged state is the average of $\rho_A$ over all gate angles. We study the asymmetry of the circuit-averaged state. The entanglement asymmetry $\Delta S_A$ of the circuit-averaged state is a lower bound on the average of $\Delta S_A$ over single circuits~\cite{SM}.

\textit{Power law of the asymmetry}---For the circuit-averaged state at late times, we derive~\cite{SM}
\begin{equation}
\Delta S_A(t)\simeq\frac12\binom{|A|}{l}\,l^{-d}\,\Vert K_l\Vert^2\,(4\pi Dt)^{-(l-1)d}.
\label{eq:law}
\end{equation}
The binomial coefficient $\binom{|A|}{l}$ is the number of sets of $l$ sites in the block. The constant $D$ is the diffusion constant of the random walk of a qubit (the mean square displacement along each axis is $2Dt$), with $D=\frac12$ on the chain~\cite{Khemani2018} and $D=\frac14$ on the square lattice~\cite{SM}. The state $|\psi\rangle$ enters through $l$ and through the anisotropy of one cluster,
\begin{equation}
K_l(\hat u)=\frac1N\Big[\langle\psi|(2\hat u\cdot\vec S)^l|\psi\rangle-\overline{\langle\psi|(2\hat u\cdot\vec S)^l|\psi\rangle}\Big],
\label{eq:K}
\end{equation}
where the bar denotes the average over all directions of the unit vector $\hat u$ [Fig.~\ref{fig:system}(c)]. The number $\Vert K_l\Vert^2$ is $(2l+1)!!/l!$ times the average of $K_l(\hat u)^2$ over all directions (Table~S1). Equation~(\ref{eq:law}) contains no fitted parameter.

Equation~(\ref{eq:law}) holds under four conditions. (a) The time is late: the region of order $t^{d/2}$ sites over which a random walk has spread is much larger than the block and than a cluster, and $t\ll L^2$ on a ring of $L$ sites~\cite{SM}. (b) All clusters are in the same state $|\psi\rangle$ with the same orientation. (c) The mean spin of a cluster is zero. (d) The block contains at least $l$ sites; a block of fewer than $l$ sites remains exactly rotation invariant at all times. Clusters of more qubits can reach a larger $l$ (End Matter).

\begin{figure}[t]
\includegraphics[width=\columnwidth]{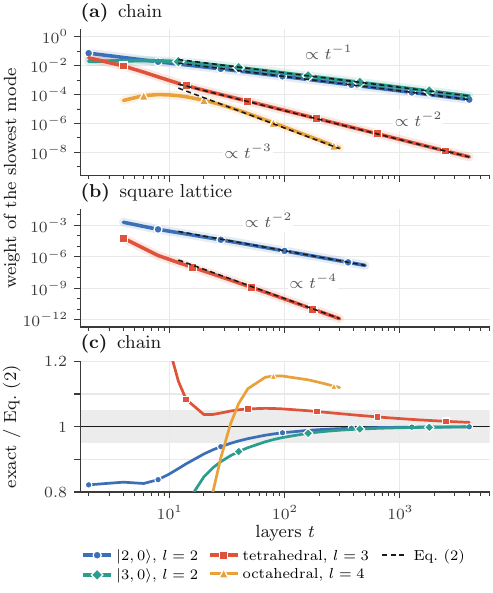}
\caption{The exact weight of the slowest mode follows Eq.~(\ref{eq:law}). All values are computed on a classical computer for the circuit-averaged state; nothing is fitted. Horizontal axis: number of layers $t$. (a) Chain. Solid lines with symbols: exact weight of the slowest mode. Dashed lines: $2^{1-|A|}$ times Eq.~(\ref{eq:law}). The blocks are the sites 1 to 3 for $|2,0\rangle$ and tetrahedral, the sites 4 to 6 for $|3,0\rangle$, and the sites 3 to 6 for octahedral. (b) Square lattice with clusters of $2\times2$ sites, for blocks of $l$ sites inside one cluster; lines as in (a). (c) Chain: the solid lines of (a) divided by the dashed lines of (a). Grey band: $\pm5\%$.}
\label{fig:law}
\end{figure}

\textit{Slowest mode}---The asymmetric part of the state of $l$ qubits of one cluster consists of the mode of spin $l$ alone~\cite{SM}. Every other mode of a block is nonzero only if the block contains more than $l$ qubits from one cluster, or $l$ qubits from each of two clusters. Each additional qubit that must have started in the cluster of another qubit multiplies the probability by a further factor proportional to $t^{-d/2}$, so every other mode decays faster. The mode of spin $l$ is the slowest mode. We call the probability that the $l$ qubits on $l$ given sites started in one cluster the amplitude of the slowest mode. In equilibrium, the autocorrelation of an operator made of $l$ densities of a conserved quantity decays as $t^{-ld/2}$~\cite{Capizzi2025,Wang2026}, with one more factor $t^{-d/2}$ than the amplitude of the slowest mode~\cite{SM}.

\textit{Exact test of Eq.~(\ref{eq:law})}---We compute the circuit-averaged state exactly on a classical computer, from the joint probability distribution of up to four random walks~\cite{SM}. Figure~\ref{fig:law} compares the exact weight of the slowest mode with the value from Eq.~(\ref{eq:law}); at late times the weight of the slowest mode is $2^{1-|A|}\Delta S_A$. On the chain, the exact weight differs from the value from Eq.~(\ref{eq:law}) by less than 2\% at $t=4000$ for $l=2$ and for $l=3$ [Figs.~\ref{fig:law}(a) and \ref{fig:law}(c)]. For $l=4$, the exact weight lies 12\% above the value from Eq.~(\ref{eq:law}) at $t=300$, where the curve of Fig.~\ref{fig:law} ends, and 4\% above at $t=4000$~\cite{SM}. On the square lattice, the exact weight lies 1\% below the value from Eq.~(\ref{eq:law}) at $t=500$ for $l=2$, and 4\% below at $t=300$ for $l=3$ [Fig.~\ref{fig:law}(b)].

\textit{Quantum Mpemba effect}---Mpemba effects have been observed with trapped ions~\cite{Joshi2024} and on a superconducting processor~\cite{Xu2025}, and have been found in random circuits~\cite{Liu2024,Turkeshi2025,Yamashika2026,Summer2026} and in classical spin chains~\cite{McRoberts2026}. For a given block and a given measure of asymmetry, two chains show a quantum Mpemba effect if the chain that starts more asymmetric is less asymmetric at every layer from some layer on. By Eq.~(\ref{eq:law}), the chain with the larger $l$ is the less asymmetric chain at late times.

We compare the tetrahedral chain, with $l=3$, and the $|2,0\rangle$ chain, with $l=2$. At $t=0$, the tetrahedral chain is the more asymmetric chain in every block of 17 to 40 neighboring sites, for $\Delta S_A$ and for $\Delta S_A^{(2)}$~\cite{SM}. By Eq.~(\ref{eq:law}), the two chains therefore show a quantum Mpemba effect in every block of 17 to 40 neighboring sites. The smallest block in which the tetrahedral chain starts more asymmetric is the block of sites 1 to 6, which contains the last three sites of one cluster and the first three sites of the next cluster. Figure~S1 of the SM shows the R\'enyi-2 asymmetry of the block of sites 1 to 6 for the circuit-averaged state, computed on a classical computer. At $t=0$, $\Delta S_A^{(2)}$ is 1.253 in the tetrahedral chain and 1.204 in the $|2,0\rangle$ chain. At $t=2$ the order is reversed, with 0.707 in the tetrahedral chain and 0.837 in the $|2,0\rangle$ chain, and the order remains reversed at every later computed layer (Table~S2). From $t=2$ on, $\Delta S_A$ gives the same order.

\begin{figure}[t]
\includegraphics[width=\columnwidth]{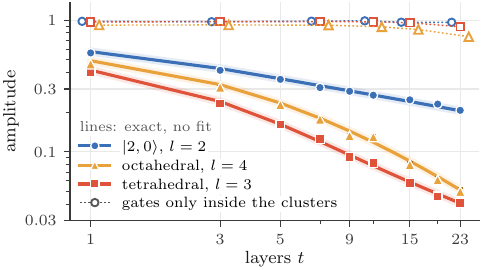}
\caption{The measured amplitudes agree with the exact amplitudes of the circuit-averaged state. Data from 48 qubits in a line on the superconducting processor ibm\_kingston. Vertical axis: amplitude of the slowest mode, which is 1 at $t=0$ for a perfect preparation. Horizontal axis: number of layers $t$. Filled symbols: measured, after the corrections for readout errors and for the loss factor. Lines: exact amplitudes of the circuit-averaged state on an open line of 48 qubits, computed with no fitted parameter. Open symbols: control circuits with gates only inside the clusters; ideally the amplitude of the control remains 1. Error bars: one standard error from resampling the random circuits.}
\label{fig:hardware}
\end{figure}

\textit{Experiment}---We run the circuits on the superconducting processor ibm\_kingston~\cite{IBMQuantum}. Each run has four steps. (1) On a line of 48 neighboring qubits, we prepare 12 clusters of four qubits in the state $|2,0\rangle$ or in the tetrahedral state, or 8 clusters of six qubits in the octahedral state. (2) We apply $t$ layers of gates $U(\phi)$, with a new random angle for every gate. (3) We measure every qubit along one axis $\hat u$, the same for all qubits, and record one outcome $\pm1$ per qubit. (4) For every set of $l$ sites inside one initial cluster, we multiply the $l$ outcomes, and we average the product over shots, circuits, sets and clusters. The depths are $t=0$, 1, 3, 5, 7, 9, 11, 15, 19 and 23, with new random circuits at each depth $t\ge1$~\cite{SM}. From the averages along several axes $\hat u$ we obtain the measured amplitude of the slowest mode, averaged over the sets and the clusters (End Matter).

We apply only two corrections (End Matter). We correct every outcome for the readout errors, which every job measures. We divide the mean products by a loss factor, measured with product states that no ideal gate $U(\phi)$ changes; the division is exact for equal depolarizing noise on every qubit. As a control, we run circuits in which every gate acts on a pair of sites inside one cluster, so that no qubit leaves a cluster and the ideal amplitude remains 1.

Figure~\ref{fig:hardware} shows the measured amplitudes and the exact amplitudes of the circuit-averaged state on an open line of 48 qubits. From 1 to 23 layers, the measured amplitude deviates from the exact amplitude by at most 4.5\% in the $|2,0\rangle$ chain, 5.1\% in the tetrahedral chain and 10.0\% in the octahedral chain (Table~S3). The systematic errors of the preparation, 5\% to 12\% at $t=0$, and of the two corrections are of the same size as the deviations. The control remains within 5\% of 1 up to 15 layers, while the amplitudes of the main circuits fall to between 0.06 and 0.25 at 15 layers (Table~S4). Noise therefore cannot account for the measured decay.

We consider the blocks of three sites inside one cluster. In the circuit-averaged state, $\Delta S_A^{(2)}$ of a block is a function of the probabilities that two given qubits of the block started in one cluster and that all three qubits started in one cluster~\cite{SM}. At $t=0$ the function gives $\ln2$ in the $|2,0\rangle$ chain and in the tetrahedral chain. We estimate the probabilities from the measured mean products, with the two corrections. After 23 layers, the estimates give $\Delta S_A^{(2)}=0.084\pm0.005$ in the $|2,0\rangle$ chain and $0.0055\pm0.0007$ in the tetrahedral chain, averaged over the blocks, with one standard error; the exact values are 0.082 and 0.0050 (Table~S5). The two measured values are estimates for circuits without noise. On the processor, expectation values that vanish without noise would add 0.006 and 0.007 to the two values~\cite{SM}.

\textit{Conclusion}---In random circuits that conserve the total spin, the initial state determines the exponent of the power law with which a block of sites approaches a rotation-invariant state. A state with a larger $l$ is less asymmetric at late times than a state with a smaller $l$, even if the state with the larger $l$ starts more asymmetric. On 48 superconducting qubits, the measured correlations agree with the exact values for the circuit-averaged state within 5\% to 10\% up to 23 layers. Equation~(\ref{eq:law}) is derived for the circuit-averaged state; whether single circuits follow Eq.~(\ref{eq:law}) at late times is an open question (End Matter)~\cite{SM}. The experiment ends before the late-time power law, and the reversal of the order has not been measured in random circuits.

\nocite{SM}

\begin{acknowledgments}
\textit{Acknowledgments}---F.O. acknowledges financial support from the Tokyo International University Personal Research Fund and Special Grant-in-Aid for Research Work. We acknowledge the use of IBM Quantum services for this work. The views expressed are those of the authors and do not reflect the official policy or position of IBM or the IBM Quantum team.
\end{acknowledgments}

\textit{AI Use Disclosure}---While preparing this manuscript, the authors used Anthropic's Claude Opus 5.5 for language refinement, code, and assistance with some derivations. The authors directed this use and checked every proof, calculation, and numerical result; all scientific content and interpretation are the responsibility of the authors.

\textit{Data availability}---The numerical data behind the figures, the measured amplitudes of the experiment and the scripts that produce the figures will be made openly available on Zenodo upon journal publication.

\nocite{Giraud2015,BaguetteBastinMartin2014,Meyer1954,Liggett1985,FGL2000,DeMasiPresutti1983,LawlerLimic2010,LesniewskiRuskai1999,Lindblad1974,Lux2014,Matthies2026,Muller2026,MarvianSpekkens2013,CoeckeFritzSpekkens2016,VuHayakawa2025,CapizziVitale2024,IBMFractional,Baertschi2019,Elben2019,Elben2020,Bjork2015,GrasslList}
\bibliography{refs}

\clearpage
\onecolumngrid
\begin{center}
\textbf{End Matter}
\end{center}
\twocolumngrid

\begin{figure}[t]
\includegraphics[width=0.64\columnwidth]{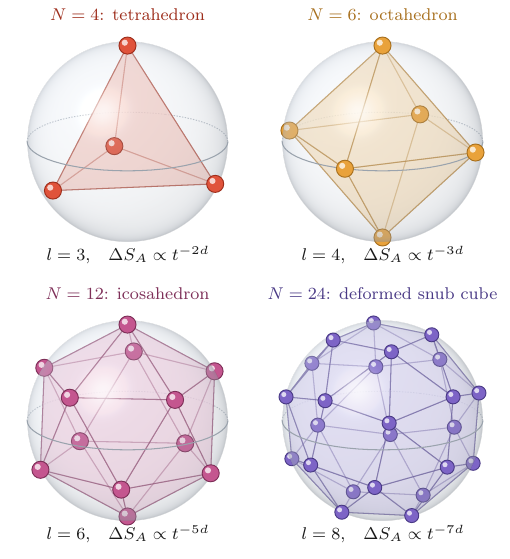}
\caption{Clusters of more qubits reach a larger $l$. Each sphere shows the Majorana stars of the state with the largest $l$ found by a numerical search for one number $N$ of qubits per cluster. $N=4$: the corners of a regular tetrahedron. $N=6$: the corners of a regular octahedron. $N=12$: the corners of a regular icosahedron~\cite{Zimba2006}. $N=24$: the corners of a snub cube, each moved by $2.6^\circ$ (deformed snub cube). Below each sphere: the value of $l$, checked in exact arithmetic, and the decay of $\Delta S_A$ that Eq.~(\ref{eq:law}) gives. Exact computations test Eq.~(\ref{eq:law}) up to $l=4$; the decays for $l=6$ and $l=8$ are predictions.}
\label{fig:larger}
\end{figure}

\textit{Larger clusters}---A cluster of more qubits can reach a larger $l$, and by Eq.~(\ref{eq:law}) a larger exponent $(l-1)d$. For every $N\le24$, we searched numerically for permutation-invariant states of $N$ qubits with the largest $l$; Table~S6 of the SM lists the largest $l$ found for each $N$. Figure~\ref{fig:larger} shows the Majorana stars of the states found for $N=4$, 6, 12 and 24, which have $l=3$, 4, 6 and 8. Exact computations test Eq.~(\ref{eq:law}) up to $l=4$ (Fig.~\ref{fig:law}); the decays for $l=6$ and $l=8$ are predictions of Eq.~(\ref{eq:law}). On the chain, for the blocks of Fig.~\ref{fig:law}(a) with clusters of four qubits, the exact weight of the slowest mode stays within 5\% of the value from Eq.~(\ref{eq:law}) from $t=36$ for $l=2$ and from $t=148$ for $l=3$. With clusters of six qubits, the exact weight stays within 5\% of the value from Eq.~(\ref{eq:law}) from $t=64$ for $l=2$ and from $t=2454$ for $l=4$. With an imperfect preparation, a small mode of a spin $r<l$ adds a term to $\Delta S_A$ that decays more slowly, as $t^{-(r-1)d}$, and is the larger term after a certain layer~\cite{SM}.

\textit{Measured amplitude}---The axes $\hat u$ of step (3) of the experiment are $\hat x$, $\hat y$ and $\hat z$ for the $|2,0\rangle$ chain. For the tetrahedral chain and the octahedral chain, the axes are $\hat x$, $\hat y$, $\hat z$ and the four body diagonals of the cube, $\hat n=(1,1,1)/\sqrt3$, $(1,-1,-1)/\sqrt3$, $(-1,1,-1)/\sqrt3$ and $(-1,-1,1)/\sqrt3$. We prepare the tetrahedral clusters with the Majorana stars along the four diagonals $\hat n$, and the octahedral clusters with the Majorana stars along $\pm\hat x$, $\pm\hat y$ and $\pm\hat z$. We denote by $f(\hat u)$ the average of step (4) for the axis $\hat u$. For each chain and each depth $t\ge1$, the average for one axis runs over 100 to 250 random circuits, with 16 or 32 shots for each circuit~\cite{SM}. Every depth has new random circuits: a circuit of the depth $t$ has $t$ layers and is not continued to a larger depth. For each chain we form one combination of the averages. For the $|2,0\rangle$ chain and pairs of sites, the combination is $\frac12[f(\hat x)+f(\hat y)]-f(\hat z)$, with the value 1 for a perfect cluster at $t=0$. For the tetrahedral chain and sets of three sites, the combination is the mean of $f(\hat n)$ over the four diagonals, with the value $\frac23$. For the octahedral chain and sets of four sites, the combination is the mean of $f$ over $\hat x$, $\hat y$ and $\hat z$ minus the mean of $f(\hat n)$ over the four diagonals, with the value $-\frac89$.

Each combination vanishes for every rotation-invariant state. A rotation-invariant state gives the same $f(\hat u)$ along every axis, so the differences in the first and in the third combination vanish. For three sites, a rotation-invariant state gives the same average along $\hat u$ and along $-\hat u$, and the product of three outcomes changes sign when the axis is reversed, so $f(\hat n)=0$. In the circuit-averaged state, the asymmetric part of the state of $l$ sites is the asymmetric part of $l$ qubits of one cluster at $t=0$, multiplied by the amplitude of the slowest mode~\cite{SM}. Each combination is linear in the state of the qubits. Because of the linearity, the average of a combination over the random circuits is the value of the combination in the circuit-averaged state, the state for which Eq.~(\ref{eq:law}) is derived. Without noise, the average of a combination over the random circuits, divided by the value for a perfect cluster at $t=0$, is therefore the amplitude of the slowest mode, averaged over the sets and the clusters. At every depth we divide by the value for a perfect cluster, and never by the value measured at $t=0$, so that the preparation error is not divided out.

\textit{Loss factor}---No ideal gate $U(\phi)$ changes a product state in which all qubits point along $+\hat u$, or all qubits point along $-\hat u$. For each of the seven axes $\hat u$, we prepare the two product states, apply random circuits of $t$ layers, and measure every qubit along $\hat u$. We use 20 random circuits per depth and 16 shots per circuit and product state. Without noise, the product of the outcomes of $k$ qubits is $+1$ for the state along $+\hat u$ and $(-1)^k$ for the state along $-\hat u$. The loss factor $\Lambda_k(t)$ for the axis $\hat u$ is the measured mean of the product of $k$ outcomes, divided by the value without noise. The loss-factor circuits run on the same line of 48 qubits, and $\Lambda_k(t)$ is averaged over the two product states and over the same sets of sites as in step (4): pairs and sets of three sites inside the four-site clusters for $k=2$ and $k=3$, and sets of four sites inside the six-site clusters for $k=4$. If every qubit has depolarizing noise of the same strength, the noise multiplies the mean product of $k$ outcomes of every state by the same factor $\Lambda_k(t)$. Noise that acts jointly on the two qubits of a gate, or differs between qubits, makes the factor depend on the state; the control circuits test the correction. We divide every mean product of $l$ outcomes of step (4) by the loss factor with $k=l$ for the same axis and the same depth. At 23 layers, the loss factor averaged over the axes is 0.58 for $k=2$, 0.48 for $k=3$ and 0.39 for $k=4$ (Table~S3).

\textit{Single circuits}---Equation~(\ref{eq:law}) is derived for the circuit-averaged state. We consider the four states of Fig.~\ref{fig:system}(b) and a block of $l$ sites inside one cluster. In every single circuit, the asymmetric part of the state of the block is a real number times the asymmetric part at $t=0$~\cite{SM}. We call the real number the amplitude of the single circuit. The mean of the amplitude over the circuits is the amplitude of the slowest mode. We denote by $V$ the variance of the amplitude over the circuits, divided by the square of the mean. We computed $V$ by state-vector simulation on a ring of 24 qubits, with 699 circuits for the $|2,0\rangle$ chain, 1026 circuits for the tetrahedral chain and 528 circuits for the octahedral chain~\cite{SM}. For the $|2,0\rangle$ chain, the largest $V$ is $0.467\pm0.010$ (one standard error), at $t=6$, and $V$ is $0.0196\pm0.0005$ at $t=42$. For the tetrahedral chain, the largest $V$ is $2.09\pm0.06$, at $t=10$, and $V$ is $0.200\pm0.005$ at $t=42$. For the octahedral chain, $V$ is $1.58\pm0.09$ at $t=40$. The layers $t=42$ and $t=40$ are the last layers that we used on the ring of 24 qubits~\cite{SM}. Whether $V$ vanishes at late times, so that single circuits follow Eq.~(\ref{eq:law}), is not known.

\end{document}


\renewcommand{\thesection}{S\arabic{section}}
\renewcommand{\theequation}{S\arabic{equation}}
\renewcommand{\thefigure}{S\arabic{figure}}
\renewcommand{\thetable}{S\arabic{table}}

\title{Supplemental Material for ``Power law of SU(2) symmetry restoration set by the initial state''}

\author{Mira\c{c} Kerem Maden}
\affiliation{Department of Physics, Ko\c{c} University, 34450 Sar{\i}yer, Istanbul, T\"urkiye}
\author{Fatih Ozaydin}
\affiliation{Institute for International Strategy and Emerging Technologies, Tokyo International University, Tokyo 170-0013, Japan}
\affiliation{Data Science \& AI Major, Tokyo International University, Tokyo 170-0013, Japan}
\affiliation{Nanoelectronics Research Center, Istanbul, T\"urkiye}
\author{\"Ozg\"ur E. M\"ustecapl{\i}o\u{g}lu}
\affiliation{Department of Physics, Ko\c{c} University, 34450 Sar{\i}yer, Istanbul, T\"urkiye}
\affiliation{T\"UB\.{I}TAK Research Institute for Fundamental Sciences (TBAE), 41470 Gebze, T\"urkiye}

\date{December 30, 2026}

\maketitle

\section{The states of the clusters}
\label{sec:states}

Table~\ref{tab:states} lists the four states of the clusters. Dicke states are the permutation-invariant states with a fixed number of qubits in $|{\downarrow}\rangle$. The state $|2,0\rangle$ is the Dicke state with two of four qubits in $|{\downarrow}\rangle$, and $|3,0\rangle$ is the Dicke state with three of six. The tetrahedral state is a superposition of the Dicke states with zero and with three of four qubits in $|{\downarrow}\rangle$, and the octahedral state is a superposition of the Dicke states with one and with five of six qubits in $|{\downarrow}\rangle$. The number $l$ is also the lowest order $k$ at which the moment $\langle\psi|(\hat u\cdot\vec S)^k|\psi\rangle$ depends on the direction of the unit vector $\hat u$~\cite{Giraud2015}. A state whose moments up to the order $l-1$ do not depend on the direction is called anticoherent to order $l-1$~\cite{Zimba2006}. A pure state of a spin $S$ has $l\le S+1$~\cite{BaguetteBastinMartin2014}; the tetrahedral state and the octahedral state reach the bound.

\begin{table}[b]
\caption{The four states of the clusters. All values are computed exactly from the states. Columns: the name of the state; the number $N$ of qubits of one cluster; the spin $S=N/2$; the state $|\psi\rangle$ in the basis $|S,m\rangle$; the positions of the Majorana stars on the unit sphere; the number $l$; the number $\Vert K_l\Vert^2$ of Eq.~(2) of the Letter; the spins $r$ of the modes of asymmetry that are zero by the symmetry of $|\psi\rangle$.}
\label{tab:states}
\begin{ruledtabular}
\begin{tabular}{lccllccl}
State & $N$ & $S$ & $|\psi\rangle$ & Majorana stars & $l$ & $\Vert K_l\Vert^2$ & Modes zero by symmetry (spin $r$)\\
\hline
$|2,0\rangle$ & 4 & 2 & $|2,0\rangle$ & two at each pole & 2 & 6 & all odd $r$\\
tetrahedral & 4 & 2 & $(|2,2\rangle+\sqrt2\,|2,-1\rangle)/\sqrt3$ & corners of a regular tetrahedron & 3 & 72 & 1, 2, 5\\
$|3,0\rangle$ & 6 & 3 & $|3,0\rangle$ & three at each pole & 2 & $\frac{32}{3}$ & all odd $r$\\
octahedral & 6 & 3 & $(|3,2\rangle-|3,-2\rangle)/\sqrt2$ & corners of a regular octahedron & 4 & 7680 & 1, 2, 3, 5, 7, 11\\
\end{tabular}
\end{ruledtabular}
\end{table}

The last column of Table~\ref{tab:states} lists the modes of asymmetry that are zero by the symmetry of $|\psi\rangle$. Some rotations leave $|\psi\rangle$ unchanged up to a phase; for the tetrahedral state, the rotations are the 12 rotations of the regular tetrahedron. All clusters have the same orientation and every gate commutes with global rotations, so the same rotations leave the state of every block unchanged, at all times and in every single circuit. A mode of spin $r$ is zero if no state of a spin $r$ is invariant under all of the rotations that leave $|\psi\rangle$ unchanged~\cite{Meyer1954}. For the four states, every mode of spin $r<l$ is zero.

The moment of order $l$ of the total spin of the chain is conserved, and the part of the moment that depends on the direction is given by the anisotropy of the clusters. We write $\vec S_{\rm tot}$ for the total spin of the chain, the sum of the spins of all $L$ qubits. Every gate commutes with the three components of $\vec S_{\rm tot}$, so the moment $\langle(2\hat u\cdot\vec S_{\rm tot})^l\rangle$ of the state of the chain is the same at all times and in every single circuit. At $t=0$ the clusters are uncorrelated, and every moment of the spin of one cluster of an order below $l$ does not depend on $\hat u$. In the expansion of $(2\hat u\cdot\vec S_{\rm tot})^l$ in the spins of the clusters, only the expectation values of the terms with all $l$ factors from one cluster therefore depend on $\hat u$. The part of the moment that depends on $\hat u$ is therefore $L\,K_l(\hat u)$ at all times and in every single circuit, with $K_l(\hat u)$ of Eq.~(3) of the Letter.

\section{Derivation of \texorpdfstring{Eq.~(2)}{Eq. (2)}}
\label{sec:law}

\textbf{Step 1: the average of one gate.} For every operator $O$ on the two qubits of a gate, the average over the angle $\phi$ of the gate is~\cite{Claeys2022}
\begin{equation}
\mathbb E_\phi\big[U(\phi)\,O\,U(\phi)^\dagger\big]=\frac12\big(O+\mathrm{SWAP}\,O\,\mathrm{SWAP}\big),
\label{eq:avgate}
\end{equation}
because the averages of $\cos^2\frac{\phi}{2}$ and of $\sin^2\frac{\phi}{2}$ are $\frac12$ and the average of $\sin\frac{\phi}{2}\cos\frac{\phi}{2}$ is zero. Averaged over the angle, the gate leaves the two qubits in place with probability $\frac12$ and exchanges the two qubits with probability $\frac12$.

\textbf{Step 2: the circuit-averaged state.} Every gate has an independent angle, so the average over all gate angles applies Eq.~(\ref{eq:avgate}) to every gate. The circuit-averaged state of the chain after $t$ layers is therefore a mixture of copies of the initial state in which the qubits are permuted among the sites. In probability theory, the random sequence of exchanges of neighbors is called the stirring process or the symmetric exclusion process~\cite{Liggett1985,FGL2000}. In the stirring process every qubit performs a random walk. A correlation of some sites in the circuit-averaged state equals the correlation of the initial state at the sites where the qubits were at $t=0$, averaged over the random walks of the qubits~\cite{Liggett1985}. The random walks of different qubits are not independent: when two qubits are on the two sites of one gate, the gate moves both qubits or neither. In one dimension, a finite number of walks of the exclusion process approaches independent Brownian motions at late times~\cite{DeMasiPresutti1983}.

\textbf{Step 3: the asymmetric part of $l$ sites.} Let $X$ be a set of $l$ sites, and let $\rho_X$ be the circuit-averaged reduced density matrix of the qubits on the sites of $X$. In one sequence of exchanges, the qubits only change sites. If the $l$ qubits on the sites of $X$ started in one cluster, the $l$ qubits are in the state $\tau_l$, the reduced density matrix of $l$ qubits of one cluster in the state $|\psi\rangle$. The state $\tau_l$ is the same for every choice of the $l$ qubits, because $|\psi\rangle$ is invariant under permutations. If the $l$ qubits started in two or more clusters, fewer than $l$ qubits come from each cluster. Fewer than $l$ qubits of one cluster are in a rotation-invariant state, and qubits of different clusters are uncorrelated, so the state of the $l$ qubits is rotation invariant. Figure~1(a) of the Letter shows both cases for the tetrahedral chain: the three qubits of the grey lines started in two clusters, and the three qubits of the red lines started in one cluster. Only the sequences of exchanges in which the $l$ qubits started in one cluster contribute to the asymmetric part of $\rho_X$:
\begin{equation}
\rho_X-\mathcal G\rho_X=q_X(t)\,\big(\tau_l-\mathcal G\tau_l\big).
\label{eq:asympart}
\end{equation}
Here $q_X(t)$ is the probability that the $l$ qubits on the sites of $X$ after $t$ layers started in one cluster; $q_X(t)$ is the amplitude of the slowest mode of the Letter. The asymmetric part $\tau_l-\mathcal G\tau_l$ consists of the mode of spin $l$ alone. A part of a spin larger than $l$ cannot be formed from $l$ spins $\frac12$. A part of a spin $r<l$ would also appear in the reduced density matrix of $r$ qubits of the cluster~\cite{Giraud2015}, and the reduced density matrix of $r<l$ qubits is rotation invariant.

\textbf{Step 4: independent walks that arrive at one site.} Let $P(t)$ be the probability that $l$ independent random walks, followed backward in time from the $l$ sites of $X$, arrive at one site after $t$ layers. After many layers, the position of one walk has a Gaussian distribution with the variance $2Dt$ along each axis. For $l$ sites close to each other, the local central limit theorem~\cite{LawlerLimic2010} then gives
\begin{equation}
P(t)\simeq l^{-d/2}\,(4\pi Dt)^{-(l-1)d/2}.
\label{eq:P}
\end{equation}
On the chain, $D=\frac12$~\cite{Khemani2018}. On the square lattice, a walk moves along a given axis only in every second layer, so $D=\frac14$.

\textbf{Step 5: the probability of one cluster.} The $l$ qubits started in one cluster if the $l$ walks arrive at $l$ different sites of one cluster. At late times the distribution of the position of a walk is nearly constant over the sites of one cluster, so the probability that the $l$ walks arrive at $l$ given sites of one cluster is close to the probability that the $l$ walks arrive at one site. A cluster has $2S$ sites. For each site of the first walk, the other $l-1$ walks can be placed on the other sites of the same cluster in $(2S-1)!/(2S-l)!$ ways, so
\begin{equation}
q_X(t)\simeq\frac{(2S-1)!}{(2S-l)!}\,P(t).
\label{eq:q}
\end{equation}

\textbf{Step 6: the correlation of $l$ sites.} We write $\vec\sigma_i$ for the Pauli operators of the qubit on the site $i$. The correlation of the sites of $X$ along the unit vector $\hat u$ is the expectation value of $\prod_{i\in X}\hat u\cdot\vec\sigma_i$. For $l$ qubits of one cluster at $t=0$, we call $c_l(\hat u)$ the part of the correlation that depends on $\hat u$. The anisotropy $K_l(\hat u)$ contains the moment of $(2\hat u\cdot\vec S)^l=(\sum_i\hat u\cdot\vec\sigma_i)^l$, where the sum runs over the $2S$ qubits of the cluster. In the expansion of the power, a term in which one qubit appears more than once reduces to a correlation of fewer than $l$ qubits, which does not depend on $\hat u$. The number of terms with $l$ different qubits is $(2S)!/(2S-l)!$, so Eq.~(3) of the Letter gives $K_l(\hat u)=\frac{(2S-1)!}{(2S-l)!}\,c_l(\hat u)$. By Eqs.~(\ref{eq:asympart}) and (\ref{eq:q}), the part of the correlation of the sites of $X$ that depends on $\hat u$ is
\begin{equation}
q_X(t)\,c_l(\hat u)=K_l(\hat u)\,P(t).
\label{eq:corr}
\end{equation}
The counting factor cancels, and no other constant appears.

\textbf{Step 7: the asymmetry near the maximally mixed state.} At late times, the qubits on the sites of a block $A$ started in different clusters with a probability close to 1. One qubit of a cluster with zero mean spin is in the maximally mixed state, so the circuit-averaged $\rho_A$ is close to the maximally mixed state. To second order in the difference between $\rho_A$ and the maximally mixed state, the entanglement asymmetry is~\cite{GourMarvianSpekkens2009,LesniewskiRuskai1999}
\begin{equation}
\Delta S_A\simeq2^{|A|-1}\,\mathrm{tr}\big[(\rho_A-\mathcal G\rho_A)^2\big].
\label{eq:quad}
\end{equation}
The trace of the square of an operator on $|A|$ qubits is $2^{-|A|}$ times the sum of the squares of the traces of the operator times each product of Pauli operators of the $|A|$ qubits. The right-hand side of Eq.~(\ref{eq:quad}) is therefore half the sum of the squares of all correlations in the block, where each correlation is taken without the part that does not change under rotations.

\textbf{Step 8: the sum over the sets of $l$ sites.} By Eq.~(\ref{eq:asympart}), the asymmetric part of $\rho_A$ at late times is a sum of terms, one for each set $X$ of $l$ sites in the block. The number $\Vert K_l\Vert^2$ is the sum of the squares of the components of $K_l$, written as a symmetric traceless tensor with $l$ indices. By Eq.~(\ref{eq:corr}), the correlations of one set $X$ therefore contribute $\Vert K_l\Vert^2P(t)^2$ to the sum of the squares. The block contains $\binom{|A|}{l}$ sets, and at late times $P(t)$ is the same for every set, so
\begin{equation}
\Delta S_A\simeq\frac12\binom{|A|}{l}\,\Vert K_l\Vert^2\,P(t)^2.
\label{eq:sum}
\end{equation}
With Eq.~(\ref{eq:P}), Eq.~(\ref{eq:sum}) is Eq.~(2) of the Letter. Every other mode of the block is nonzero only if the block contains more than $l$ qubits from one cluster, or $l$ qubits from each of two clusters. Each additional qubit that must have started in the cluster of another qubit multiplies the probability by a further factor of order $t^{-d/2}$, so every other mode decays faster than the mode of spin $l$. At late times the weight of the slowest mode is therefore $\mathrm{tr}[(\rho_A-\mathcal G\rho_A)^2]=2^{1-|A|}\Delta S_A$. For $l$ sites inside one cluster, Eq.~(\ref{eq:asympart}) gives the weight of the slowest mode at every $t$: the weight is $q_X(t)^2$ times the weight at $t=0$. In the same approximation as Eq.~(\ref{eq:quad}), $\Delta S_A^{(2)}\simeq2\Delta S_A$.

\textbf{Tests.} All values of the tests are computed exactly on a classical computer (Sec.~\ref{sec:numerics}). The exact computation uses the random walks of the stirring process, which are not independent (Step 2). Steps 4 and 5 derive Eq.~(\ref{eq:q}) for independent random walks. We do not prove that $q_X(t)$ of the stirring process approaches the right-hand side of Eq.~(\ref{eq:q}) at late times. The tests therefore check Eq.~(2), with the prefactor, for the random walks of the stirring process.

On the chain, the exact weight of the slowest mode divided by the value from Eq.~(2) is 0.9995 for $|2,0\rangle$, 0.9992 for $|3,0\rangle$ and 1.013 for the tetrahedral state at $t=4000$. For the octahedral state, the ratio is 1.12 at $t=300$, where the curve of Fig.~2 of the Letter ends, and 1.040 at $t=4000$. On the square lattice, the ratio is 0.989 at $t=500$ for two neighboring sites of a $|2,0\rangle$ cluster, and 0.963 at $t=300$ for three sites of a tetrahedral cluster. Figure~2(a) of the Letter shows only even $t$. At early times the weight at odd $t$ lies off the curve through the even $t$, because odd layers and even layers act on different pairs of sites of the block.

For the four blocks of Fig.~2(a) of the Letter, the exact $\Delta S_A$ divided by the value from Eq.~(2) is 0.9865 for $|2,0\rangle$, 0.9998 for the tetrahedral state, 0.9776 for $|3,0\rangle$ and 0.9953 for the octahedral state at $t=4000$. On the square lattice, the ratio of $\Delta S_A$ to Eq.~(2) is 0.988 at $t=500$ for $l=2$ and 0.961 at $t=300$ for $l=3$. On the chain, for $l=2$ and $t\ge1000$, the difference between the ratio and 1 decreases as $t^{-1/2}$ for $\Delta S_A$ and as $t^{-1}$ for the weight of the slowest mode.

\textbf{Finite ring.} Condition (a) of the Letter requires $t\ll L^2$ on a ring of $L$ sites. In the stirring process on a ring, at $t\gg L^2/D$, the $l$ qubits on a set $X$ of $l$ sites started on any $l$ different sites of the ring with equal probability. The qubit on the second site of $X$ then started in the cluster of the qubit on the first site with the probability $\frac{2S-1}{L-1}$, because $2S-1$ of the other $L-1$ sites belong to the cluster. The qubit on the third site started in the same cluster with the probability $\frac{2S-2}{L-2}$, and so on. At $t\gg L^2/D$, the probability that the $l$ qubits started in one cluster is therefore
\begin{equation}
q_X(\infty)=\prod_{k=1}^{l-1}\frac{2S-k}{L-k}.
\label{eq:ring}
\end{equation}
On a ring, the weight of the slowest mode of a block of $l$ sites therefore does not decay to zero. By Eq.~(\ref{eq:asympart}), the weight at $t\gg L^2/D$ is $q_X(\infty)^2$ times the weight for $l$ qubits of one cluster at $t=0$. For large $L$, the weight at $t\gg L^2/D$ decreases as $L^{-2(l-1)}$.

\textbf{Imperfect preparation.} An imperfect preparation can add a small mode of a spin $r<l$ to the reduced density matrix of $r$ qubits of one cluster. We consider an imperfect state that is the same in every cluster, has zero mean spin, and is invariant under every permutation of the qubits of a cluster, as $|\psi\rangle$ is. Steps 3 to 8 then apply to the mode of spin $r$ in the same way as to the mode of spin $l$. Modes of different spins are orthogonal under the trace, so the weights of the two modes add in Eq.~(\ref{eq:quad}). At late times, $\Delta S_A$ is therefore the sum of two terms: Eq.~(2) of the Letter, and Eq.~(2) with $l$ replaced by $r$. In the two terms, the number $\Vert K_r\Vert^2$ for a spin $r$ is $2^r[(2S-1)!/(2S-r)!]^2$ times the weight of the mode of spin $r$ in the reduced density matrix of $r$ qubits of one cluster. For the four states of Table~\ref{tab:states} and $r=l$, the number is $\Vert K_l\Vert^2$ of the Letter. The term of the spin $r$ decays as $t^{-(r-1)d}$, more slowly than the term of the spin $l$, and is the larger term after a certain layer. For a block of three sites in a tetrahedral chain with a small mode of spin 2, the two terms are equal at $t=\Vert K_3\Vert^2/(9\pi\Vert K_2\Vert^2)$. If the imperfect state has a nonzero mean spin, the mode of spin 1 adds a term that does not decay, because the mean spin is conserved.

\textbf{Single circuits.} Equation~(2) of the Letter is derived for the circuit-averaged state. The entanglement asymmetry is a relative entropy, $\Delta S_A=\mathrm{tr}[\rho_A(\ln\rho_A-\ln\mathcal G\rho_A)]$~\cite{GourMarvianSpekkens2009}. The relative entropy is jointly convex~\cite{Lindblad1974}, and the average $\mathcal G$ over the rotations is linear. The entanglement asymmetry of an average of states is therefore at most the average of the entanglement asymmetries of the states. The entanglement asymmetry of the circuit-averaged state is therefore a lower bound on the average of $\Delta S_A$ over single circuits.

For a block of $l$ sites inside one cluster, we computed the variation of the asymmetric part of the state of the block between single circuits, by state-vector simulation (Sec.~\ref{sec:numerics}). Every mode of a spin below $l$ is zero in every single circuit (Sec.~\ref{sec:states}). Among the operators on $l$ qubits that rotate as a spin $l$, only one, up to a factor, is invariant under the rotations that leave $|\psi\rangle$ unchanged. In every single circuit, the asymmetric part of the state of the block is therefore a real number times $\tau_l-\mathcal G\tau_l$ of Eq.~(\ref{eq:asympart}). We call the real number the amplitude of the single circuit. The mean of the amplitude over the circuits is the amplitude $q_X(t)$ of the circuit-averaged state on the same ring. We denote by $V$ the variance of the amplitude over the circuits, divided by the square of the mean. The weight of the slowest mode, averaged over the circuits, is $1+V$ times the weight in the circuit-averaged state on the same ring. The blocks are the sites 1 and 2 for $|2,0\rangle$, the sites 1 to 3 for the tetrahedral state and the sites 1 to 4 for the octahedral state.

On a ring of 24 qubits, we used 699 circuits for the $|2,0\rangle$ chain, 1026 circuits for the tetrahedral chain and 528 circuits for the octahedral chain. A ring of 24 qubits contains six clusters of four qubits or four clusters of six qubits. Every circuit has independent random gate angles, drawn as in the Letter. For each circuit and after every layer, we computed the amplitude of the block on the same sites of every cluster of the ring. The amplitude after layer $t$ is the amplitude of the circuit that consists of the first $t$ layers. For the tetrahedral chain, we also used the block of the sites 0 to 2 of every cluster, the mirror image of the block of the sites 1 to 3; the two blocks have the same distribution of the amplitude. We took $q_X(t)$ from the exact computation of the circuit-averaged state on the same ring (Sec.~\ref{sec:numerics}). We estimated the variance of the amplitude as the mean, over the circuits and over the blocks of all clusters, of the square of the difference between the amplitude and $q_X(t)$. The errors of $V$ are one standard error, from the variation between the circuits. We used only the layers at which the finite ring changes $q_X(t)$ by less than 10\%. We evaluated $V$ at even $t$. On the ring of 24 qubits, the last even layer that we used is $t=42$ for the clusters of four qubits and $t=40$ for the clusters of six qubits.

For the $|2,0\rangle$ chain, the largest $V$ is $0.467\pm0.010$, at $t=6$, and $V$ is $0.0196\pm0.0005$ at $t=42$. For the tetrahedral chain, the largest $V$ is $2.09\pm0.06$, at $t=10$, and $V$ is $0.200\pm0.005$ at $t=42$. In both chains, $V$ decreases from each even layer to the next between the layer of the largest $V$ and $t=42$. For the octahedral chain, $V$ is $1.58\pm0.09$ at $t=40$. In the octahedral chain, $V$ is still larger than 1 at the last layer that we used, so the computation does not show whether $V$ becomes small at later layers.

We compare the circuits of gates $U(\phi)$ with circuits in which every gate is the identity or SWAP, each with probability $\frac12$. Applied to an operator $O$ on the two qubits, the identity gives $O$ and SWAP gives $\mathrm{SWAP}\,O\,\mathrm{SWAP}$, so the average of the two results is $\frac12(O+\mathrm{SWAP}\,O\,\mathrm{SWAP})$. By Eq.~(\ref{eq:avgate}), the result of applying a gate $U(\phi)$ to $O$, averaged over the angle $\phi$, is the same operator. Both sets of circuits therefore have the same circuit-averaged state. In a single circuit of identity and SWAP gates, the qubits only change sites. The amplitude is therefore 1 if the $l$ qubits of the block started in one cluster, and 0 otherwise. The mean of the amplitude is $q_X(t)$ and the variance is $q_X(t)[1-q_X(t)]$, so $V=\frac{1}{q_X(t)}-1$. At $t=40$ on the ring of 24 qubits, the exact $q_X(t)$ gives $V=6.1$ for the block of the $|2,0\rangle$ chain and $V=64.6$ for the block of the tetrahedral chain. With the gates $U(\phi)$, $V$ at $t=40$ on the ring of 24 qubits is $0.0242\pm0.0007$ for the $|2,0\rangle$ chain and $0.229\pm0.005$ for the tetrahedral chain. The circuit-averaged state therefore does not determine $V$. Whether $V$ vanishes at late times, so that single circuits follow Eq.~(2), is not known.

\section{Relation to long-time tails}
\label{sec:tails}

Power-law tails are known for a quench with a conserved U(1) charge. In one dimension, local observables approach the equilibrium values as $t^{-1/2}$, with an amplitude set by the difference between the initial and the equilibrium fluctuations of the charge~\cite{Lux2014}. If the initial and the equilibrium fluctuations agree, a tail $t^{-3/2}$ remains~\cite{Matthies2026,Muller2026}. The case $l=2$ of Eq.~(2) has the same origin as the U(1) tails: the initial state fixes a second moment of a conserved quantity, and diffusion spreads the second moment. For U(1), the second moment is invariant under the symmetry, and the tail appears in symmetric observables. For SU(2), the part of the second moment that depends on the direction is the asymmetry itself.

In equilibrium, the autocorrelation of an operator made of $l$ conserved densities decays as $t^{-ld/2}$, because all $l$ random walks must return to the position of the operator~\cite{Capizzi2025}; the decay has been observed with trapped ions for one to four densities~\cite{Wang2026}. In our initial states every cluster has the same anisotropy, so the first walk may end in any cluster, and only $l-1$ factors $t^{-d/2}$ remain. The correlation therefore decays as $t^{-(l-1)d/2}$, and the entanglement asymmetry as $t^{-(l-1)d}$.

\section{Measures of asymmetry}
\label{sec:measures}

The R\'enyi-$\alpha$ asymmetry is $\Delta S_A^{(\alpha)}=S_\alpha(\mathcal G\rho_A)-S_\alpha(\rho_A)$, where $S_\alpha(\rho)=\frac{1}{1-\alpha}\ln\mathrm{tr}\rho^\alpha$ is the R\'enyi entropy of the order $\alpha$, with $0<\alpha<\infty$. Near the maximally mixed state, the expansion of the R\'enyi entropy to second order gives
\begin{equation}
\Delta S_A^{(\alpha)}\simeq\frac{\alpha}{2}\,2^{|A|}\,\mathrm{tr}\big[(\rho_A-\mathcal G\rho_A)^2\big].
\label{eq:renyi}
\end{equation}
At late times, the R\'enyi asymmetries of different orders $\alpha$ therefore differ only by the factor $\alpha$, and the order of two chains is the same for every $\alpha$. The trace norm $\Vert\rho_A-\mathcal G\rho_A\Vert_1$ decays as the square root of the trace in Eq.~(\ref{eq:renyi}) and gives the same order of two chains at late times. The trace norm equals the trace distance of $\rho_A$ to the set of rotation-invariant states within a factor of 2.

In the $|2,0\rangle$ chain, the state of the block is invariant under every rotation about $\hat z$; in the tetrahedral chain, under the 12 rotations of the regular tetrahedron. A channel that commutes with rotations keeps every invariance of a state, so no channel that commutes with rotations maps one block state onto the other. Some asymmetry monotones, the measures that do not increase under channels that commute with rotations, therefore rank the two blocks in opposite orders~\cite{MarvianSpekkens2013,CoeckeFritzSpekkens2016}. A quantum Mpemba effect between the two chains therefore cannot hold for all monotones at once, as thermomajorization requires for thermal relaxation~\cite{VuHayakawa2025}, and a statement of the effect must name the measure.

\section{The order at \texorpdfstring{$t=0$}{t=0} and the six-qubit crossing}
\label{sec:crossing}

\begin{figure}[t]
\includegraphics[width=8.6cm]{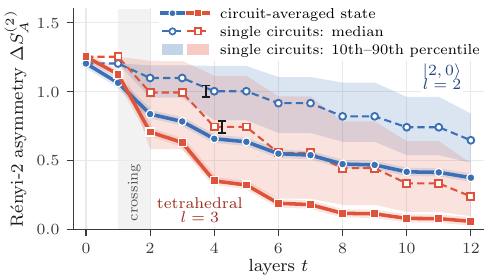}
\caption{The order of the two chains is reversed between $t=1$ and $t=2$ (grey band, crossing). All values are computed on a classical computer; the figure contains no data from the processor. Vertical axis: R\'enyi-2 asymmetry $\Delta S_A^{(2)}$ of the block of sites 1 to 6 on a ring of 20 sites. Horizontal axis: number of layers $t$. Blue: $|2,0\rangle$ chain. Red: tetrahedral chain. Thick solid lines with filled symbols: circuit-averaged state. Dashed lines with open symbols: median of $\Delta S_A^{(2)}$ over 200 single circuits. Bands: 10th to 90th percentile over the same 200 single circuits. Error bars at $t=4$: standard errors projected for a proposed measurement of one circuit (Sec.~\ref{sec:experiment}).}
\label{fig:crossing}
\end{figure}

At $t=0$ we compared the tetrahedral chain and the $|2,0\rangle$ chain in every block of at most 40 neighboring sites, for $\Delta S_A$ and for $\Delta S_A^{(2)}$ (Sec.~\ref{sec:numerics}). In every block of 17 to 40 sites, the tetrahedral chain starts more asymmetric than the $|2,0\rangle$ chain for both measures. In blocks of 6 to 16 sites, the order depends on the number of sites, on the position of the block and on the measure. In no block of 7, 8 or 9 sites, and in no block of fewer than six sites, does the tetrahedral chain start more asymmetric. A block of three sites or of four sites inside one cluster has the same $\Delta S_A$ and the same $\Delta S_A^{(2)}$ in the two chains. The smallest block in which the tetrahedral chain starts more asymmetric is the block of sites 1 to 6, the block of Fig.~\ref{fig:crossing}. The block contains the last three sites of the cluster on the sites 0 to 3, and the first three sites of the cluster on the sites 4 to 7.

The order in large blocks follows from the family of the rotated copies of the state of one cluster. Every rotation changes the tetrahedral state, except the 12 rotations of the regular tetrahedron, so the rotated copies of the tetrahedral state form a family with three parameters. The state $|2,0\rangle$ is invariant under every rotation about $\hat z$, so the rotated copies of $|2,0\rangle$ form a family with two parameters. For a block of many sites, the R\'enyi asymmetries grow as half the number of parameters times the logarithm of the number of sites~\cite{CapizziVitale2024}. The computed $\Delta S_A$ at $t=0$ grows in the same way. Between a block of 20 whole clusters (80 sites) and a block of 40 whole clusters (160 sites), $\Delta S_A$ grows by 1.045 in the tetrahedral chain and by 0.692 in the $|2,0\rangle$ chain. The two values are close to $\frac32\ln2=1.040$ and to $\ln2=0.693$.

Table~\ref{tab:six} gives $\Delta S_A$ and $\Delta S_A^{(2)}$ of the block of sites 1 to 6 for the circuit-averaged state on an infinite chain. For $\Delta S_A^{(2)}$, the tetrahedral chain is the more asymmetric chain at $t=0$ and at $t=1$, and the less asymmetric chain at $t=2$ and at every later computed layer. From $t=2$ on, $\Delta S_A$ and all computed R\'enyi asymmetries give the same order. Figure~\ref{fig:crossing} is computed on a ring of 20 sites. Up to $t=7$ no random walk from the block can go around the ring, so the ring gives the values of the infinite chain, and the circuit-averaged values of Fig.~\ref{fig:crossing} agree with Table~\ref{tab:six} within 0.15\% for $t\le6$.

\begin{table}[b]
\caption{Asymmetry of the block of sites 1 to 6 for the circuit-averaged state on an infinite chain. All values are computed on a classical computer, by exact enumeration of all outcomes of the averaged gates; the table contains no data from the processor. Rows: number of layers $t$. Columns: the entanglement asymmetry $\Delta S_A$ and the R\'enyi-2 asymmetry $\Delta S_A^{(2)}$, each for the $|2,0\rangle$ chain and for the tetrahedral chain.}
\label{tab:six}
\begin{ruledtabular}
\begin{tabular}{ccccc}
$t$ & $\Delta S_A$, $|2,0\rangle$ & $\Delta S_A$, tetrahedral & $\Delta S_A^{(2)}$, $|2,0\rangle$ & $\Delta S_A^{(2)}$, tetrahedral\\
\hline
0 & 1.27745 & 1.28840 & 1.20397 & 1.25276\\
1 & 1.09936 & 1.09721 & 1.06362 & 1.12587\\
2 & 0.58941 & 0.41265 & 0.83680 & 0.70660\\
3 & 0.48697 & 0.32529 & 0.78310 & 0.63007\\
4 & 0.34263 & 0.14336 & 0.65772 & 0.35196\\
5 & 0.31768 & 0.12252 & 0.63557 & 0.32192\\
6 & 0.25607 & 0.06382 & 0.54969 & 0.18964\\
\end{tabular}
\end{ruledtabular}
\end{table}

The order at early times depends on the R\'enyi index $\alpha$. At $t=0$, the tetrahedral chain is the more asymmetric chain only for $\alpha>0.811$. After layer 1, the tetrahedral chain is the more asymmetric chain only for $\alpha>1.026$. From layer 2 on, the tetrahedral chain is the less asymmetric chain for every $\alpha$. For $\alpha<0.811$ the tetrahedral chain is the less asymmetric chain at every computed layer, and the order is never reversed.

\section{Experiment}
\label{sec:experiment}

\textbf{Processor and gate.} The processor is ibm\_kingston, a superconducting processor with 156 qubits, used through the IBM Quantum Platform~\cite{IBMQuantum}. The native two-qubit gate is $e^{-i\theta ZZ/2}$ with a free angle $0<\theta\le\frac{\pi}{2}$~\cite{IBMFractional}. Up to a global phase, the gate of Eq.~(1) of the Letter is $U(\phi)=e^{-i\phi(XX+YY+ZZ)/4}$, a Heisenberg exchange gate. Here $XX$, $YY$ and $ZZ$ are products of Pauli operators of the two qubits, and the three terms commute. We realize $U(\phi)$ with three native gates, one for each term, and with single-qubit basis changes between the native gates. Every circuit is written directly in native gates. We apply only two corrections to the measured outcomes, for the readout errors and for the loss factor.

\textbf{Preparation.} Circuits that prepare every permutation-invariant state are known~\cite{Baertschi2019}. For ibm\_kingston, a numerical search gave preparation circuits on a line of qubits with 6 native two-qubit gates for each state of four qubits, and with 15 native two-qubit gates for the octahedral state. The End Matter of the Letter gives the orientation of the tetrahedral clusters and of the octahedral clusters. At $t=0$ the measured amplitudes are 0.949 in the $|2,0\rangle$ chain, 0.940 in the tetrahedral chain and 0.877 in the octahedral chain, in place of 1. The preparation errors are therefore 5\% to 12\%.

\textbf{Circuits.} The line of 48 neighboring qubits has open ends and contains 12 clusters of four qubits or 8 clusters of six qubits. The sites are numbered 0 to 47, and the layers act on the pairs of sites given in the Letter. Every gate has an independent random angle, and every depth uses new random circuits. An even layer acts only on pairs of sites inside the clusters and does not change the measured combinations, so we use $t=0$ and odd depths only. The $|2,0\rangle$ chain uses 100 random circuits at every depth, with 16 shots per circuit and measurement axis. The tetrahedral and octahedral chains use 40 circuits at $t=0$ and 120 to 250 circuits per depth for $t\ge1$, with 16 shots per circuit and axis for $t\le11$ and 32 for $t\ge15$. The deepest circuit contains 1740 native two-qubit gates. The run of 10 December 2026 took $6.3\times10^5$ shots.

\textbf{Measurement, corrections and errors.} The End Matter of the Letter gives the measurement axes, the combinations of the outcomes and the procedure for the loss factor. For the readout correction, every job also prepares all qubits in $|0\rangle$ and all qubits in $|1\rangle$, with 960 shots for each of the two states. The outcomes give the readout errors of each qubit, and we correct every outcome of the job for the readout errors. All errors are standard errors from a bootstrap over the random circuits with 1000 resamples, in which the main circuits and the loss-factor circuits are both resampled.

\textbf{Results.} Table~\ref{tab:hw} gives the exact amplitudes, the measured amplitudes and the loss factors. From 1 to 23 layers, the measured amplitude differs from the exact amplitude by at most 2.6 standard errors at every depth. A fit of one factor times the exact curve to the measured amplitudes at $t\ge1$ gives the factors $0.989\pm0.007$ for the $|2,0\rangle$ chain, $0.985\pm0.013$ for the tetrahedral chain and $0.962\pm0.011$ for the octahedral chain, with statistical errors only. Against the exact curve with no factor, $\chi^2$ is 11.9, 5.9 and 25.6 for 9 depths: the $|2,0\rangle$ chain and the tetrahedral chain agree with the exact curve, and the octahedral chain lies 4\% below the exact curve. The systematic errors of the preparation and of the two corrections are of the same size as the deviations. We therefore claim an agreement of 5\% to 10\%, and not the precision of the fitted factors. The 23 layers do not reach the late-time power laws. Power-law fits between $t=5$ and $t=23$ give $t^{-0.33\pm0.02}$, $t^{-0.93\pm0.04}$ and $t^{-0.97\pm0.03}$ for the measured amplitudes of the three chains, and the exponents 0.37, 0.91 and 0.97 for the exact curves. The late-time exponents $(l-1)/2$ of the amplitude are 0.5, 1 and 1.5. In Fig.~3 of the Letter, the octahedral curve lies above the tetrahedral curve because an octahedral cluster has six sites and a tetrahedral cluster has four; for the same reason the octahedral curve reaches the late-time slope later.

\begin{table*}[t]
\caption{Amplitude of the slowest mode on the line of 48 qubits of the processor ibm\_kingston. Rows: number of layers $t$. Columns ``exact'': amplitude of the circuit-averaged state on an open line of 48 qubits, computed on a classical computer. Columns ``measured'': measured on the processor, after the corrections for the readout errors and for the loss factor; the errors are one standard error from the bootstrap over the random circuits. Columns $\Lambda_2$, $\Lambda_3$ and $\Lambda_4$: measured loss factors for the products of 2, 3 and 4 outcomes, averaged over the axes. The deviations and the numbers of standard errors quoted in the text are computed from unrounded values.}
\label{tab:hw}
\begin{ruledtabular}
\begin{tabular}{cccccccccc}
 & \multicolumn{2}{c}{$|2,0\rangle$ chain} & \multicolumn{2}{c}{tetrahedral chain} & \multicolumn{2}{c}{octahedral chain} & & & \\
$t$ & exact & measured & exact & measured & exact & measured & $\Lambda_2$ & $\Lambda_3$ & $\Lambda_4$\\
\hline
0 & 1.000 & $0.949\pm0.004$ & 1.000 & $0.940\pm0.004$ & 1.000 & $0.877\pm0.004$ & 1.00 & 1.00 & 1.01\\
1 & 0.576 & $0.564\pm0.009$ & 0.417 & $0.404\pm0.010$ & 0.492 & $0.465\pm0.010$ & 0.95 & 0.94 & 0.92\\
3 & 0.429 & $0.416\pm0.007$ & 0.241 & $0.232\pm0.007$ & 0.324 & $0.309\pm0.009$ & 0.92 & 0.89 & 0.86\\
5 & 0.359 & $0.355\pm0.007$ & 0.162 & $0.161\pm0.006$ & 0.234 & $0.228\pm0.007$ & 0.87 & 0.83 & 0.80\\
7 & 0.318 & $0.307\pm0.007$ & 0.119 & $0.125\pm0.006$ & 0.180 & $0.176\pm0.006$ & 0.84 & 0.78 & 0.74\\
9 & 0.290 & $0.288\pm0.006$ & 0.094 & $0.091\pm0.004$ & 0.144 & $0.132\pm0.005$ & 0.80 & 0.74 & 0.68\\
11 & 0.270 & $0.269\pm0.007$ & 0.078 & $0.082\pm0.004$ & 0.118 & $0.130\pm0.005$ & 0.76 & 0.70 & 0.63\\
15 & 0.241 & $0.248\pm0.006$ & 0.059 & $0.058\pm0.003$ & 0.085 & $0.080\pm0.004$ & 0.70 & 0.61 & 0.54\\
19 & 0.220 & $0.230\pm0.006$ & 0.048 & $0.046\pm0.003$ & 0.065 & $0.061\pm0.003$ & 0.64 & 0.55 & 0.47\\
23 & 0.205 & $0.206\pm0.007$ & 0.041 & $0.041\pm0.003$ & 0.051 & $0.050\pm0.003$ & 0.58 & 0.48 & 0.39\\
\end{tabular}
\end{ruledtabular}
\end{table*}

\textbf{Control.} In the control circuits, every layer acts on the pairs of sites $(0,1),(2,3),\dots$, which lie inside the clusters. No qubit leaves a cluster, so the ideal amplitude remains 1. The control uses the same 48 qubits, the same depths and nearly the same number of gates as the main circuits, with 30 random circuits per depth. Table~\ref{tab:control} gives the measured amplitude of the control, divided by the measured amplitude at $t=0$ in Table~\ref{tab:hw}. At 23 layers the control is 1.01, 0.95 and 0.85 for the three chains, while the amplitude of the main circuits falls to 0.22, 0.04 and 0.06 of the value at $t=0$. From 1 to 7 layers, the control lies 2\% to 5\% above 1. We attribute the excess to a loss correction that is too large by the same 2\% to 5\%; the excess compensates a part of the preparation error at $t\ge1$. From the control, the accuracy of the loss correction is about 5\% for $l=2$ and for $l=3$, and 15\% for $l=4$ at the deepest layer.

\begin{table}[b]
\caption{Control circuits, with gates only inside the clusters, measured on the same 48 qubits of the processor ibm\_kingston. Entry: measured amplitude of the control after $t$ layers, divided by the measured amplitude at $t=0$ in Table~\ref{tab:hw}, with one standard error; the ideal value is 1. Columns: number of layers $t$. Rows: the three chains.}
\label{tab:control}
\begin{ruledtabular}
\begin{tabular}{lcccccc}
$t$ & 1 & 3 & 7 & 11 & 15 & 23\\
\hline
$|2,0\rangle$ chain & $1.03\pm0.01$ & $1.02\pm0.01$ & $1.04\pm0.01$ & $1.04\pm0.01$ & $1.02\pm0.01$ & $1.01\pm0.01$\\
tetrahedral chain & $1.03\pm0.01$ & $1.04\pm0.01$ & $1.04\pm0.01$ & $1.03\pm0.01$ & $1.02\pm0.01$ & $0.95\pm0.01$\\
octahedral chain & $1.05\pm0.01$ & $1.05\pm0.01$ & $1.05\pm0.01$ & $1.01\pm0.01$ & $0.97\pm0.02$ & $0.85\pm0.02$\\
\end{tabular}
\end{ruledtabular}
\end{table}

\textbf{Second line of qubits.} We repeated the experiment on a line of 24 other qubits of the same processor, with new random circuits. A fit of one factor times the exact curve of an open line of 24 qubits gives the factors $1.010\pm0.011$, $0.988\pm0.019$ and $0.970\pm0.015$ for the three chains. With no factor, $\chi^2$ is 13.1, 13.2 and 16.2 for 9 depths.

\textbf{Modes of lower spin.} An imperfect preparation can add a small mode of a spin below $l$, which decays more slowly than the mode of spin $l$. Two combinations vanish for perfect clusters and perfect gates and detect a mode of a lower spin. The combination for pairs of sites, evaluated in the tetrahedral chain and in the octahedral chain, detects a mode of spin 2. The combination for sets of three sites, evaluated in the octahedral chain, detects a mode of spin 3. On the line of 48 qubits, in units of the amplitudes, without the loss correction and averaged over $t\ge1$, the combinations are $0.0007\pm0.0009$ for pairs in the tetrahedral chain, $0.0000\pm0.0008$ for pairs in the octahedral chain, and $0.0011\pm0.0005$ for sets of three sites in the octahedral chain. At every depth the combinations lie within 1.7 standard errors of zero, while the uncorrected amplitudes lie between 0.02 and 0.54.

\textbf{R\'enyi-2 asymmetry of three sites.} Let $A$ be a block of three sites $i$, $j$ and $k$ inside one cluster of four sites, in the $|2,0\rangle$ chain or in the tetrahedral chain. For a set $X$ of two or three sites of $A$, $q_X(t)$ is the probability that the qubits on the sites of $X$ after $t$ layers started in one cluster; for $X=A$ the probability is $q_A(t)$. We write $Q(t)$ for the sum of $q_X(t)^2$ over the three pairs of sites of $A$. The trace $\mathrm{tr}\rho_A^2$ is $\frac18$ times the sum of the squares of the expectation values of all 64 products of Pauli operators of the three qubits; the identity contributes 1 to the sum. In the circuit-averaged state, the expectation value of every Pauli operator of one qubit is zero. The expectation value of a product of Pauli operators on the sites of $X$ is $q_X$ times the expectation value for qubits of one cluster at $t=0$. For two qubits of one cluster, the expectation value of the product of two different Pauli operators is zero. The expectation value of the product of two equal Pauli operators is $\frac23$ along $\hat x$, $\frac23$ along $\hat y$ and $-\frac13$ along $\hat z$ in the state $|2,0\rangle$, and $\frac13$ along every axis in the tetrahedral state. The products of two Pauli operators therefore contribute $Q$ to the sum in the $|2,0\rangle$ chain and $\frac13Q$ in the tetrahedral chain. For three qubits of one cluster in the state $|2,0\rangle$, every product of three Pauli operators has the expectation value zero. For three qubits of one cluster in the tetrahedral state, the squares of the 27 expectation values add up to 2. The products of three Pauli operators therefore contribute nothing in the $|2,0\rangle$ chain and $2q_A^2$ in the tetrahedral chain. The rotation-invariant combinations of the products are $\vec\sigma_i\cdot\vec\sigma_j$, $\vec\sigma_i\cdot\vec\sigma_k$ and $\vec\sigma_j\cdot\vec\sigma_k$ for the three pairs of sites, and $\vec\sigma_i\cdot(\vec\sigma_j\times\vec\sigma_k)$. In the circuit-averaged state, the expectation value of $\vec\sigma_i\cdot\vec\sigma_j$ is $q_X$ for the pair $X$ of the sites $i$ and $j$, and the expectation value of $\vec\sigma_i\cdot(\vec\sigma_j\times\vec\sigma_k)$ is zero. The rotation-invariant combinations therefore contribute $\frac13Q$ to the sum in both chains, and $\mathrm{tr}(\mathcal G\rho_A)^2=\frac18(1+\frac13Q)$. Therefore
\begin{equation}
\Delta S_A^{(2)}=\ln\Big[1+\frac{2Q}{3+Q}\Big]\ \ \text{($|2,0\rangle$ chain)},\qquad
\Delta S_A^{(2)}=\ln\Big[1+\frac{6\,q_A^2}{3+Q}\Big]\ \ \text{(tetrahedral chain)}.
\label{eq:three}
\end{equation}
At $t=0$ all probabilities are 1, and both expressions give $\ln2$.

On the processor, we evaluate Eq.~(\ref{eq:three}) from mean products of outcomes. For a set $X$ of two or three sites of $A$ and an axis $\hat u$, we write $f_X(\hat u)$ for the mean, over shots and circuits, of the product of the outcomes of the qubits on the sites of $X$ along $\hat u$. Every $f_X(\hat u)$ carries the corrections for the readout errors and for the loss factor. The average $f(\hat u)$ of the End Matter of the Letter is the mean of $f_X(\hat u)$ over the sets and the clusters. In the numerator for the $|2,0\rangle$ chain, $q_X$ of a pair is $\frac12[f_X(\hat x)+f_X(\hat y)]-f_X(\hat z)$. In the two denominators, $q_X$ of a pair is three times the mean of $f_X(\hat u)$ over the measured axes, which is the measured expectation value of $\vec\sigma_i\cdot\vec\sigma_j$. In the numerator for the tetrahedral chain, $q_A$ is the mean of $f_A(\hat n)$ over the four diagonals $\hat n$ of the End Matter of the Letter, divided by $\frac23$. The square of a mean over the $C$ random circuits is estimated without bias. For the values $x_c$ of the circuits, the estimate is the sum of $x_cx_{c'}$ over all pairs of different circuits $c\neq c'$, divided by $C(C-1)$. We evaluate Eq.~(\ref{eq:three}) for each of the 48 blocks, four in each of the 12 clusters, and average over the blocks.

Table~\ref{tab:three} gives the result. From 1 to 23 layers, the measured values differ from the exact values by at most 2.1 standard errors. At $t=0$ the measured values are 0.666 in the $|2,0\rangle$ chain and 0.654 in the tetrahedral chain, in place of $\ln2=0.693$, because of the preparation errors. After 23 layers, the measured value in the $|2,0\rangle$ chain is $15\pm2$ times the measured value in the tetrahedral chain; the exact ratio is 16.4.

Equation~(\ref{eq:three}) holds without noise, and the loss factor corrects the mean products for depolarizing noise. The measured values of Table~\ref{tab:three} are therefore estimates of $\Delta S_A^{(2)}$ for circuits without noise, and are not the R\'enyi-2 asymmetry of the noisy state of the processor. Equation~(\ref{eq:three}) sets to zero every expectation value that vanishes without noise. The data contain four kinds of the expectation values. The first kind is the mean outcome of a single qubit along $\hat x$, $\hat y$ and $\hat z$, without the loss correction; averaged over the 48 qubits, the mean outcome is at most 0.035 in magnitude at every depth. The second kind is $f_A(\hat u)$ along $\hat x$, $\hat y$ and $\hat z$. The third kind is the difference $f_X(\hat x)-f_X(\hat y)$ of a pair in the $|2,0\rangle$ chain. The fourth kind is the part of $f_X(\hat u)$ of a pair that depends on the axis in the tetrahedral chain. We add the contributions of the four kinds of expectation values to the sums of the squares in the numerators of Eq.~(\ref{eq:three}), with every square estimated without bias. After 23 layers, the values of Table~\ref{tab:three} then grow by $0.006\pm0.004$ in the $|2,0\rangle$ chain and by $0.0073\pm0.0014$ in the tetrahedral chain. The mean outcomes of single qubits alone give $0.0051\pm0.0017$ and $0.0050\pm0.0006$. After 23 layers, the expectation values that vanish without noise are therefore as large as the measured value in the tetrahedral chain.

\begin{table}[t]
\caption{R\'enyi-2 asymmetry $\Delta S_A^{(2)}$ of a block of three sites inside one cluster, from Eq.~(\ref{eq:three}), averaged over the 48 blocks of the line of 48 qubits. Rows: number of layers $t$. Columns ``exact'': Eq.~(\ref{eq:three}) with the exact probabilities of the circuit-averaged state on an open line of 48 qubits, computed on a classical computer. Columns ``measured'': Eq.~(\ref{eq:three}) with the mean products measured on the processor ibm\_kingston on 10 December 2026, after the corrections for the readout errors and for the loss factor; the errors are one standard error from the bootstrap over the random circuits. The measured values are estimates for circuits without noise. The numbers of standard errors and the ratio quoted in the text are computed from unrounded values.}
\label{tab:three}
\begin{ruledtabular}
\begin{tabular}{ccccc}
 & \multicolumn{2}{c}{$|2,0\rangle$ chain} & \multicolumn{2}{c}{tetrahedral chain}\\
$t$ & exact & measured & exact & measured\\
\hline
0 & 0.693 & $0.666\pm0.002$ & 0.6931 & $0.6544\pm0.0037$\\
1 & 0.420 & $0.414\pm0.007$ & 0.2264 & $0.2172\pm0.0085$\\
3 & 0.277 & $0.263\pm0.006$ & 0.0990 & $0.0933\pm0.0044$\\
5 & 0.209 & $0.206\pm0.006$ & 0.0536 & $0.0523\pm0.0031$\\
7 & 0.172 & $0.163\pm0.006$ & 0.0338 & $0.0358\pm0.0027$\\
9 & 0.149 & $0.147\pm0.005$ & 0.0234 & $0.0245\pm0.0017$\\
11 & 0.132 & $0.130\pm0.005$ & 0.0171 & $0.0178\pm0.0014$\\
15 & 0.109 & $0.115\pm0.005$ & 0.0103 & $0.0107\pm0.0009$\\
19 & 0.093 & $0.100\pm0.005$ & 0.0069 & $0.0071\pm0.0008$\\
23 & 0.082 & $0.084\pm0.005$ & 0.0050 & $0.0055\pm0.0007$\\
\end{tabular}
\end{ruledtabular}
\end{table}

\textbf{Crossing after one step.} In two separate runs on 27 November 2026, we measured a reversal of the order after one step, with gates of one fixed angle. A line of 12 qubits contains three clusters, on the sites 0 to 3, 4 to 7 and 8 to 11. The set $A$ contains the sites 1, 2, 3, 8, 9 and 10: three qubits of the first cluster and three qubits of the third cluster. We call $g$ the R\'enyi-2 asymmetry of $A$ in the tetrahedral chain minus the R\'enyi-2 asymmetry of $A$ in the $|2,0\rangle$ chain. Ideally $g=\ln\frac{21}{20}=0.049$ at $t=0$, so the set $A$ starts more asymmetric in the tetrahedral chain. One gate $U(\phi)$ on each of the pairs $(3,4)$ and $(7,8)$ exchanges spin between the clusters and lowers $g$. As a control, the same gates on the pairs $(0,1)$ and $(10,11)$, inside the clusters, ideally leave $g$ unchanged. We measure the six qubits along all 729 combinations of the axes $\hat x$, $\hat y$ and $\hat z$, correct the outcomes for the readout errors and reconstruct the state of the six qubits. Without gates between the clusters, the two sets of three qubits are independent, and the 27 combinations of one set suffice. Two independent halves of the shots give two estimates $\rho_1$ and $\rho_2$ of the state, and $\Delta S_A^{(2)}=\ln\{\mathrm{tr}(\rho_1\rho_2)/\mathrm{tr}[(\mathcal G\rho_1)(\mathcal G\rho_2)]\}$. Per setting and chain, we use 8000 shots for the control and 4000 shots without gates (27 settings each), and 280, 400 and 200 shots for the gates between the clusters at $\phi=\frac{\pi}{2}$, $\frac{\pi}{4}$ and $\frac{3\pi}{4}$ (729 settings each); the readout calibration uses 10000 shots per basis state in the run with $\phi=\frac{\pi}{2}$ and the control, and 5000 in the other run. The errors come from simulated repetitions with a noise model of the 12 qubits. Without gates, $g=+0.053\pm0.014$. With gates inside the clusters at $\phi=\frac{\pi}{2}$, $g=+0.034\pm0.009$. With gates between the clusters, $g=+0.013\pm0.041$, $-0.44\pm0.09$ and $-1.02\pm0.17$ at $\phi=\frac{\pi}{4}$, $\frac{\pi}{2}$ and $\frac{3\pi}{4}$; the ideal values are $-0.041$, $-0.413$ and $-0.924$. The crossing of Fig.~\ref{fig:crossing}, with random gate angles, has not been measured.

\textbf{Proposed measurement of the crossing in random circuits.} Randomized measurements~\cite{Elben2019,Elben2020} can measure the crossing of Fig.~\ref{fig:crossing}: random single-qubit rotations on the six qubits, used in two repetitions of one circuit, give $\mathrm{tr}\rho_A^2$, and a random global rotation before the single-qubit rotations, in a third repetition, gives $\mathrm{tr}(\mathcal G\rho_A)^2$. We simulated the protocol for one fixed circuit at layer 4, with outcomes sampled from the exact states of the block and $9\times10^5$ shots per chain, and obtained the standard errors 0.043 for the $|2,0\rangle$ chain and 0.044 for the tetrahedral chain, which are the error bars at $t=4$ in Fig.~\ref{fig:crossing}. In five circuits, the values of the two chains differ by 2.0 to 7.6 standard errors.

\textbf{What the experiment tests.} The amplitude of the circuit-averaged state can be computed on a classical computer. The measurement therefore tests the prepared states and the symmetry of the gates, and does not test a prediction that is otherwise out of reach.

\section{Larger clusters}
\label{sec:larger}

A cluster of $N$ qubits in a permutation-invariant state is a spin $S=N/2$. A cluster of more qubits can reach a larger $l$ and, by Eq.~(2) of the Letter, a faster decay. For every $N\le24$ we searched numerically for the state with the largest $l$. Starting from 60 to 100 random states, we minimized the parts of the moments of the spin of the cluster that depend on the direction, up to a given order. We count an order as reached when the parts that depend on the direction fall below $10^{-13}$; at the next order the parts never fell below $10^{-3}$. Table~\ref{tab:larger} lists the largest $l$ found. For $N\le20$ the values agree with states found numerically in Refs.~\cite{Bjork2015,GrasslList}. Figure~4 of the Letter shows the Majorana stars of the states for $N=4$, 6, 12 and 24; for the four states, we checked $l$ in exact arithmetic. Equation~(2) is tested numerically up to $l=4$, and the decays for $l=6$ and $l=8$ are predictions. The coefficients of all states in the basis $|S,m\rangle$ will be made available with the data of the Letter.

\begin{table*}[t]
\caption{Largest $l$ found by the numerical search for a cluster of $N$ qubits in a permutation-invariant state. Computed on a classical computer. First row: number $N$ of qubits of the cluster. Second row: largest $l$ found.}
\label{tab:larger}
\begin{ruledtabular}
\begin{tabular}{cccccccccccccccccccccccc}
$N$ & 2 & 3 & 4 & 5 & 6 & 7 & 8 & 9 & 10 & 11 & 12 & 13 & 14 & 15 & 16 & 17 & 18 & 19 & 20 & 21 & 22 & 23 & 24\\
\hline
$l$ & 2 & 2 & 3 & 2 & 4 & 3 & 4 & 3 & 4 & 4 & 6 & 4 & 5 & 4 & 6 & 5 & 6 & 5 & 6 & 5 & 6 & 6 & 8\\
\end{tabular}
\end{ruledtabular}
\end{table*}

\section{Numerical methods}
\label{sec:numerics}

We compute the circuit-averaged state from the exact evolution of the joint probability distribution of up to four random walks under the averaged gates. The evolution gives the probabilities $q_X(t)$ of Sec.~\ref{sec:law} and, for blocks of up to four sites, the circuit-averaged state of the block. On the square lattice with periodic boundary conditions, one period of the circuit has four layers. Layer 1 acts on the horizontal pairs of sites that join neighboring clusters, layer 2 on the vertical pairs that join neighboring clusters, layer 3 on the horizontal pairs inside the clusters, and layer 4 on the vertical pairs inside the clusters. For two walks we use a square lattice of $512\times512$ sites, on which no walk can go around the lattice up to the times shown. For three walks we use a square lattice of $72\times72$ sites; the finite size changes the weights by less than 0.05\%. For the block of six sites, we enumerate all outcomes of the averaged gates at early times and sample the random walks at later times; the two methods agree to $7\times10^{-5}$ for $t\le6$. An independent code reproduced the main values.

At $t=0$ the state of a block is a product of reduced density matrices of clusters. The reduced density matrix of $k$ qubits of one cluster acts only on the permutation-invariant states of the $k$ qubits, which form a spin $\frac k2$. For blocks of up to 40 sites, and for blocks of 20 and of 40 whole clusters, we compute $\Delta S_A$ and $\Delta S_A^{(2)}$ at $t=0$ in the basis of the spins. The average over the rotations reduces to an integral over one Euler angle $\beta$. We evaluate the integral by Gauss--Legendre quadrature in $\cos\beta$, with $n+4$ points for a block of $n$ sites; the quadrature is exact for the polynomials in the integrand. For the block of sites 1 to 6, the values agree with the row $t=0$ of Table~\ref{tab:six} to all digits shown.

For single circuits, we evolve the state vector of a ring of up to 24 qubits, apply the gates one by one, and obtain the state of a block by a partial trace. One circuit conserves the moments of the total spin up to the order 8 to $2\times10^{-16}$. The dashed lines of Fig.~\ref{fig:crossing} are medians over 200 single circuits on the ring of 20 sites, and the bands extend from the 10th to the 90th percentile. The medians lie above the values of the circuit-averaged state, because the average over circuits removes asymmetric parts whose sign differs between circuits.

The surfaces of Fig.~1(c) of the Letter are rendered by ray casting. The source files of all figures, the measured values of the experiment and the scripts for the larger clusters will be made available with the data of the Letter.

\emph{Use of AI.} Anthropic's Claude Opus 5.5 assisted with language refinement, with scripts, and with some of the derivations; the authors checked every proof and validated every script.

\bibliography{refs}